%% file: iclr2027_conference.tex
\documentclass{article} %
\usepackage{iclr2027_conference,times}

\input{math_commands.tex}

\usepackage{hyperref}
\usepackage{url}
\usepackage{booktabs,array,amssymb,graphicx}
\usepackage{tabularx,multirow}
\usepackage{placeins}
\usepackage{wrapfig}
\usepackage{float}
\usepackage[table]{xcolor}

\AddToHook{env/figure/begin}{%
  \setlength{\parskip}{0pt}%
  \setlength{\abovecaptionskip}{6pt}%
  \setlength{\belowcaptionskip}{0pt}}
\AddToHook{env/table/begin}{%
  \setlength{\abovecaptionskip}{0pt}%
  \setlength{\belowcaptionskip}{4pt}}
\usepackage{enumitem}
\usepackage{needspace}

\title{AlignDiag: Stage-Aware Multi-Source Diagnosis
for Cross-Hardware Training Migration}

\author{%
{\fontsize{10.95}{14}\selectfont\bfseries
Tianyi Zhou\textsuperscript{1,2}\quad
Zhixin Wang\textsuperscript{1,3}\quad
Junwei Chen\textsuperscript{1,4}\quad
Siyuan Feng\textsuperscript{1,}\thanks{Corresponding author: Siyuan Feng (\href{mailto:syfeng@sii.edu.cn}{syfeng@sii.edu.cn}).}\endgraf}
\vspace{8pt}
{\fontsize{10}{13}\selectfont
\textsuperscript{1}\,Shanghai Innovation Institute, Shanghai, China\\
\textsuperscript{2}\,Fudan University, Shanghai, China\\
\textsuperscript{3}\,Zhejiang University, Hangzhou, Zhejiang, China\\
\textsuperscript{4}\,East China Normal University, Shanghai, China\endgraf}
}

\makeatletter
\renewcommand{\@maketitle}{%
  \vbox{\hsize\textwidth\centering
    {\@parboxrestore\LARGE\sc\@title\par}
    \vspace{16pt}
    {\normalfont\@author\par}
    \vspace{16pt}}}
\makeatother
\hypersetup{
  pdftitle={AlignDiag: Stage-Aware Multi-Source Diagnosis for Cross-Hardware Training Migration},
  pdfauthor={Tianyi Zhou, Zhixin Wang, Junwei Chen, Siyuan Feng}
}

\iclrfinalcopy %
\begin{document}

\maketitle

\begin{abstract}
Large language model training increasingly spans accelerator generations and vendors as model development outpaces datacenter renewal.
Common frameworks make such migration practical, yet backend-specific implementations can introduce legitimate numerical differences under finite-precision arithmetic.
Meanwhile, similar losses may conceal internal faults whose effects propagate through subsequent computations.
Reliable diagnosis must distinguish permissible drift from material errors and separate their sources from downstream effects.
We introduce AlignDiag, the first staged multi-source diagnostic framework for training migration.
It builds a contract-grounded evidence library that distinguishes noise, permitted drift, and controlled faults while preserving their provenance and lineage.
Building on this structured evidence, a semi-automated procedure selects role-aware rules without using evaluated metrics to define labels.
With these rules fixed, AlignDiag automatically detects material divergence, localizes multiple error sources through iterative intervention, and uses targeted replay to verify their effects on downstream computations.
Across our experiments, we organize 5,861 comparison pairs into 844 controlled groups covering expected variation and injected faults.
Overall, AlignDiag achieves 98.61\% accuracy distinguishing drift from faults.
In prospective evaluations across GPU and NPU platforms, AlignDiag recovers injected source sets and validates endpoint recovery through joint interventions and individual withdrawals.
When all sources are initially visible, multi-source localization reduces scans by 36.0\% over a one-at-a-time strategy while preserving complete source recovery.
\end{abstract}

\section{Introduction}
\label{sec:introduction}

Large language models (LLMs) are rapidly expanding the capabilities and applications of artificial intelligence, driving continued innovation in model architectures and computing infrastructure.
Recent models such as GPT-6 Astra~\citep{openai2026gpt6astra}, Claude Opus 5.5~\citep{anthropic2026opus55}, and Qwen3.8-Flash-Next~\citep{qwen2026flashnext} illustrate the rapid evolution of model capabilities and computational efficiency.
The hardware landscape is similarly diverse, spanning accelerator generations and vendors with different balances of compute throughput, memory capacity, and interconnect bandwidth.
Across applications from edge devices to data centers, model requirements must fit available resources, cost constraints, and hardware availability~\citep{lin2023awq,guo2026zorse}.
Deploying and adapting models across hardware platforms is therefore an important link between model development and practical use.

Training correctness depends on the underlying hardware stack~\citep{xie2026mmasim}.
After migration, differences in operator mapping, compute precision, and communication can alter numerical results under finite-precision arithmetic.
These differences do not necessarily indicate training errors, but they complicate verification that migration preserves the intended training semantics~\citep{zhan2025allclose,lu2025trainverify}.

Related work addresses two connected questions: how to assess differences between executions, and how to localize the error sources that produce them.
For discrepancy assessment, differential testing identifies inconsistencies across implementations and execution configurations~\citep{pham2019cradle,liu2023nnsmith}, while formal verification checks whether execution plans are equivalent to a model's logical specification~\citep{lu2025trainverify}.
At the task-output level, DriftBench uses output drift to assess migration risk arising from changes in serving environments~\citep{vitale2026driftbench}.
These approaches provide assessment evidence at different levels, while cross-hardware training also requires accounting for the numerical properties of different training states to distinguish permitted variation from actual errors.
For source diagnosis, TTrace uses same-input module comparisons to separate local discrepancies from upstream propagation~\citep{jiang2025ttrace}, while OpGuard controls benign numerical variation and uses the first bitwise mismatch as a diagnostic lead~\citep{zhou2026opguard}.
These systems connect execution discrepancies to internal computation sites.
When multiple sources interact, we further investigate how to identify sources obscured by propagation or masking and validate whether their joint correction restores logits, loss, and parameter updates.
Table~\ref{tab:intro-system-comparison} summarizes the comparison of related systems.

\input{tables/intro_system_comparison}

Our goal is to establish criteria for cross-hardware training alignment that
allow numerical variation, and to connect these decisions to internal error
localization and validation of multiple error sources.
We also aim to diagnose problems in short training windows,
supporting early detection and efficient migration debugging.
This requires addressing three key challenges.

Reliable validation and diagnosis face three challenges.
First, bitwise differences need not imply faults, while similar losses can conceal internal errors, making it difficult to distinguish numerical variation from errors through these comparisons alone.
Second, establishing reliable decision rules requires accounting for the different numerical properties of probabilities, gradients, and optimizer states.
These differences limit the applicability of a single threshold and make systematic validation of stage-specific criteria necessary.
Finally, error propagation and interactions among multiple sources complicate attribution even after an error is detected.
Upstream deviations propagate downstream, and multiple sources can mask one another's effects, so a local correction alone does not establish the root cause.

To address these challenges, we present AlignDiag, a semi-automatic framework for validating and
diagnosing cross-hardware training migration through calibrated alignment assessment and iterative intervention.
The core idea is to use controlled samples to establish alignment criteria
for different training states, then use these decisions to guide iterative
diagnosis.
Local changes and downstream responses to interventions provide evidence
about error sources.
Specifically, AlignDiag ensures:
1) key internal tensors and training states are compared before and after
migration to identify meaningful deviations beyond normal numerical variation;
2) labeled samples are used to select metrics, calibrate thresholds, and
combine rules to obtain executable criteria for different training states;
3) misaligned locations are compared under identical inputs, local errors
are iteratively neutralized, and remaining deviations are checked, followed
by joint interventions and withdrawal of each intervention in turn to verify
source contributions and downstream recovery.

For training framework developers and model migration teams, AlignDiag
provides internal computation checks and error-source diagnosis during
cross-hardware migration.
Our evidence library contains 844 experimental groups and 5,861 comparison pairs across model architectures, hardware stacks, and training stages.
AlignDiag achieves forward and backward pair-weighted accuracies of 99.07\% and 94.17\%, with an overall pair-weighted accuracy of 98.61\%.
Compared with a one-at-a-time strategy, multi-source
localization reduces scans by 36.0\% when all sources are initially visible,
while preserving complete source recovery.
These results demonstrate accurate detection, efficient multi-source localization,
and recovery validation for migration debugging.

\Needspace{5\baselineskip}
In summary, our contributions are:
\begin{enumerate}[topsep=2pt,itemsep=2pt,parsep=0pt,partopsep=0pt]
    \item We build a controlled evidence library for cross-hardware training validation, with independent labels and grouping of samples that share a common origin to support rule calibration and evaluation.
    \item We introduce a semi-automatic method that selects and calibrates metrics and decision rules for different training states, then validates and freezes the rules before evaluation.
    \item We design a diagnostic procedure that detects training deviations, localizes multiple error sources, and validates their effects through comparisons under identical inputs, iterative neutralization, joint interventions, and withdrawal of individual interventions.
\end{enumerate}

\section{Background and Motivation}
\label{sec:background}

We consider the same intended training update on two hardware stacks, holding the model, initial state, inputs, and update rules fixed while allowing specified implementation changes.
Alignment assessment determines whether observed numerical variation preserves these training requirements.

\subsection{Numerical Variation and Alignment Assessment}
\label{sec:numerical-variation-assessment}

Hardware migration can change numerical results without changing intended computation.
Different backends may evaluate reductions in different orders or round intermediate results at different points; with finite precision, these choices change outputs even when the mathematical operation is unchanged~\citep{goldberg1991floatingpoint,pytorch2026numericalaccuracy}.
For migration comparisons that permit implementation-dependent numerical variation, requiring all compared states to agree bitwise can be overly strict~\citep{zhou2026opguard}, while tolerance-based approaches~\citep{wang2025d3,jiang2025ttrace} may miss errors.

Loss alone cannot establish correctness: spatially, averaging dilutes changes (\(\Delta L=B^{-1}\sum_i\Delta\ell_i\)); temporally, loss precedes backward and optimizer steps~\citep{pytorch2026optimization}.
Production cases confirm that inconsistent updates can remain hidden in loss metrics~\citep{jiang2025traincheck,zhou2026opguard}.
Internal-state checks complement loss monitoring by examining gradients and parameter updates directly.

Reliable assessment therefore requires complementary measures with criteria matched to the training state.
Single measures provide partial views; combining metrics across training stages offers more complete assessment~\citep{klabunde2025resi}.
Training stages differ in numerical scale, sensitivity, and accumulation paths, so a common threshold can impose different levels of strictness.
Stage- and implementation-aware calibration matches the criteria to these numerical conditions~\citep{budzinskiy2026stability,sarkar2026tolerance}.
Learning and validating these rules requires samples distinguishing permitted changes from faults, with labels independent of evaluated metrics~\citep{jiang2025traincheck}.

\subsection{Error Propagation and Localization}
\label{sec:error-propagation-localization}

Locating training errors is harder than detecting them.
Backends may fuse, split, or distribute operations to suit target hardware, so operator calls no longer match one-to-one.
Localization therefore needs common semantic boundaries, not identical execution order~\citep{lu2025trainverify,zhou2026opguard}.

Additionally, errors may be detected later than introduced~\citep{jiang2025ttrace,zhou2026opguard}.
An incorrect gradient produced during backward computation may be detected only when updated parameters are checked; restoring affected parameters removes downstream symptoms without addressing the source~\citep{guo2020audee,cleve2005causes}.
An anomaly shows where a problem becomes visible; a successful restoration shows where effects can be blocked; neither alone establishes the true origin.
Reliable localization must match corresponding computations and distinguish error sources from their later effects.
For example, a Softmax mismatch following an RMSNorm fault may arise from error propagation or an additional local fault.
Same-input comparisons with a trusted implementation distinguish local discrepancies from upstream propagation.
A local fault may remain hidden under inputs produced by an upstream error and become visible after that upstream computation is corrected.
Repeating the same-input checks after cumulative neutralization therefore tests remaining sites under the changed inputs.
Joint interventions then assess whether the identified sources together restore logits, loss, and parameter updates.

\section{Overview}
\label{sec:overview}

\begin{figure}[!t]
  \centering
  \vspace*{-10pt}%
  \includegraphics[width=\linewidth]{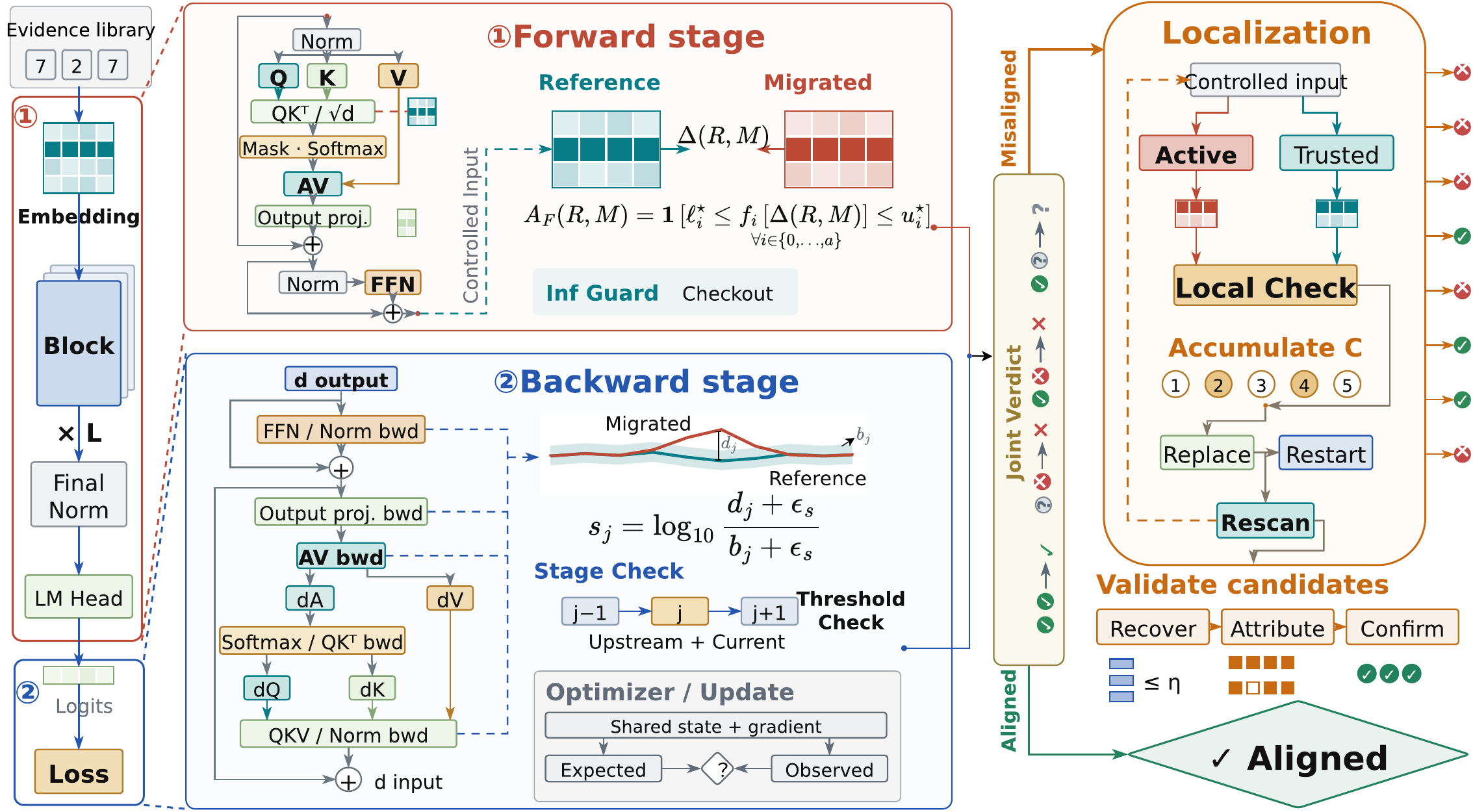}\par\nointerlineskip
  \caption{\textbf{AlignDiag overview.} Controlled evidence supports frozen rules for forward, backward, and optimizer checks. Violations guide same-input localization, cumulative neutralization and rescanning, exact-set recovery, contribution analysis, and fresh paired confirmation. Optimizer checks share the same pre-update conditions. Curves and status combinations are schematic.}
  \label{fig:aligndiag-overview}
\end{figure}

AlignDiag compares reference and migrated training executions under controlled conditions and connects alignment assessment to multi-source diagnosis and intervention-based validation (Figure~\ref{fig:aligndiag-overview}).
The evidence library and frozen rules at the top support two complementary assessment dimensions—forward and backward—that validate migration correctness from different perspectives.
Forward assessment examines numerical consistency of outputs and activations, while backward assessment checks gradient correctness and optimizer state evolution.
Violating states and their dependency context feed the localization, recovery, and confirmation procedures on the right.

Task-level benchmarks and test outputs alone do not establish whether an observed numerical discrepancy reflects permitted variation or a training fault.
Calibrating this distinction requires controlled comparisons with independently justified labels, motivating our evidence library.
The evidence library organizes reference repeats, permitted implementation changes, and controlled faults into interpretable comparisons.
Labels distinguish permitted variation from violations using evidence independent of the metrics under evaluation.
Records with shared origins are grouped before data splitting, preventing related observations from crossing calibration, validation, and test partitions.
The resulting rules and thresholds are frozen after independent validation.

Forward assessment examines numerical consistency through exact comparisons of outputs and activations from matched executions; backward assessment validates gradient correctness using scale-normalized comparisons across registered stages, including optimizer state checks against declared equations.
Together, these two dimensions provide complementary evidence of training correctness, ensuring that agreement in one direction does not mask violations in the other. Accordingly, AlignDiag declares misalignment whenever a violation is confirmed and establishes alignment only when all required checks pass.

When misalignment is detected, localization identifies multiple error sources through iterative intervention at registered boundaries.
Same-input comparisons identify local discrepancies; active computations are replaced with trusted references cumulatively, with remaining sites rescanned to expose masked sources.
Joint interventions verify whether the identified source set restores required endpoints, while individual withdrawals assess each source's contribution.
Fresh paired executions confirm repeat-stable recovery.

\section{System Design}
\label{sec:system-design}

\subsection{State-Aware Alignment Metrics}
\label{sec:alignment-metrics}

To assess migration correctness, we distinguish acceptable numerical variation from real errors that disrupt training.
Hardware migration introduces kernel-induced numerical variation~\citep{pytorch2026numericalaccuracy}, while misalignment errors may arise in operators, gradient synchronization, or optimizer execution, affecting later states and parameter updates~\citep{jiang2025ttrace,jiang2025traincheck,micikevicius2018mixed}.
These varied sources call for complementary checks across training stages.

AlignDiag organizes metrics around three aspects of a training update.
\textbf{Numerical Value Consistency} compares observed values using exact and tolerance-based elementwise checks, maximum absolute difference, relative \(L_2\) distance, and infinity counts (\(E,A,D_{\max},D_{\mathrm{rel}},C_{\infty}\)).
These checks capture different numerical signatures: elementwise agreement, the largest local deviation, aggregate tensor deviation, and exceptional values.
For finite matched tensors \(x\) and \(y\), \(E(x,y)\) indicates numerical equality at every coordinate, and \(A(x,y)\) requires \(|x_i-y_i|\le a+r|y_i|\) for every coordinate.
Here \(a\) and \(r\) are absolute and relative tolerances; \(D_{\max}(x,y)=\max_i|x_i-y_i|\), \(D_{\mathrm{rel}}(x,y)=\|y-x\|_2/\|x\|_2\) for a nonzero reference norm, and \(C_{\infty}(y)\) counts positive and negative infinities.
Section~\ref{sec:rule-construction} specifies which registered states and checks contribute to each decision.

\textbf{Optimizer State Consistency} checks whether the optimizer evolves correctly from its supplied gradient and pre-update states.
For Adam, these inputs define the expected moments
\begin{equation}
m_t^{\star}=\beta_1m_{t-1}+(1-\beta_1)g_t,
\qquad
v_t^{\star}=\beta_2v_{t-1}+(1-\beta_2)g_t^2.
\end{equation}
For \(z\in\{m,v\}\), the residual \(R_z=\|z_t-z_t^{\star}\|_2/\max(\|z_t^{\star}\|_2,\epsilon_d)\) measures departure from that expected evolution, with \(\epsilon_d>0\) stabilizing the denominator.
Using the supplied inputs isolates optimizer mechanics; the stage-chain checks in Section~\ref{sec:rule-construction} also examine whether those inputs carry upstream errors.

\textbf{Update Behavior Consistency} checks how the expected update is applied to parameters.
For AdamW, the expected parameter state is
\begin{equation}
\theta_t^{\star}=(1-\eta\lambda)\theta_{t-1}
-\eta\frac{m_t^{\star}/(1-\beta_1^t)}
{\sqrt{v_t^{\star}/(1-\beta_2^t)}+\varepsilon_{\mathrm{opt}}},
\end{equation}
using the execution's moment coefficients \(\beta_1,\beta_2\), learning rate \(\eta\), weight decay \(\lambda\), and optimizer stabilizer \(\varepsilon_{\mathrm{opt}}\).
Comparing the actual increment \(\Delta\theta_t=\theta_t-\theta_{t-1}\) with \(\Delta\theta_t^{\star}=\theta_t^{\star}-\theta_{t-1}\), \(B_{\mathrm{sign}}\) counts sign disagreements among coordinates with nonzero expected increments, divided by the number of such coordinates.
\(B_{\mathrm{lost}}\) is the fraction of all coordinates with a zero actual increment despite a nonzero expected increment.
Together, these metrics assess numerical precision, optimizer mechanics, and update application.

\subsection{Semi-Automated Rule Construction}
\label{sec:rule-construction}

AlignDiag evaluates individual metrics and their combinations on well-labeled samples organized into dependency-audited groups, guiding the metric selection in Section~\ref{sec:alignment-metrics}.
Observations with shared origins remain in the same split, and label--metric dependency audits separate labeling evidence from the metrics being evaluated.
With the metric inventory and rule structure fixed, automatic calibration fits state-specific thresholds to balance false alarms and missed faults.
Matched controls provide tolerance estimates for checks based on normal variation.

Forward calibration orients scores so that larger values indicate disagreement and maximizes the mean of group-weighted aligned and misaligned recalls; ties favor higher weaker-class recall and then smaller threshold magnitude.
Backward calibration uses the largest registered score among permitted-variation calibration records as its boundary.
The optimizer-state residual boundary is \(\tau_{\mathrm O}=\max\{10^{-7},4r_{\max}\}\), where \(r_{\max}\) is the largest calibration residual.
Thresholds are frozen after meeting predefined criteria on independent validation groups.
The resulting configuration binds each rule to its metric definition, applicable states, semantic mappings, and handling of missing or non-finite values and dtype conversions.

At runtime, AlignDiag applies its frozen rules through two complementary assessment dimensions: forward and backward.
Each dimension returns its decision, coverage, and supporting observations.
These results jointly determine the overall verdict: a confirmed violation of any required check establishes misalignment, while alignment requires a non-empty set of required checks, complete coverage, and agreement across all required checks from both dimensions.
Missing required evidence leaves the result undecided in the absence of a confirmed violation, and the report identifies which observations are needed to complete the assessment.

\textbf{Forward assessment.} Forward checks apply exact numerical comparisons to states selected by the frozen evidence mapping.
Exact comparisons and supplementary infinity checks use separate registered state sets; distance summaries describe observations without entering this forward decision.
For passing cases, the supplementary branch checks infinity counts against calibrated thresholds when enabled.
This branch combines sensitivity to exceptional-value patterns with tolerance evidence from the registered states.
The forward violation indicator is
\begin{equation}
v_{\mathrm F}=b_{\mathrm F}\lor\left(c_{\mathrm F}\land\neg a_{\mathrm F}\right),
\end{equation}
where \(b_{\mathrm F}\) indicates a violation established by the base checks, \(c_{\mathrm F}\) indicates an alert triggered by the supplementary count check, and \(a_{\mathrm F}\) indicates that all registered tolerance checks pass.
The tolerance checks can therefore suppress a supplementary alert without overturning a base violation.

\textbf{Backward assessment.} Backward checks measure stage-wise deviations relative to matched controls, so each deviation is interpreted against the numerical variation observed at that stage. For stage \(j\), the deviation score is
\begin{equation}
s_j=\log_{10}\frac{D_{\max}(x_j,y_j)+\epsilon_s}{\displaystyle\max_{c\in\mathcal C_j}D_{\max}(x_j,c_j)+\epsilon_s},
\end{equation}
where \(x_j\) and \(y_j\) are the matched reference and migrated tensors, \(\mathcal C_j\) is the matched-control pool, and \(\epsilon_s\) is a numerical stabilizer. AlignDiag jointly examines the current gradient stage and its registered upstream stages, reporting misalignment if any valid score exceeds the frozen boundary. A locally consistent stage can still carry an error introduced upstream; examining the registered stage chain preserves this propagation context. Triggering stages and observations are retained for subsequent diagnosis.

Given the supplied gradient and pre-update states, AlignDiag additionally computes expected optimizer states and parameter increment from the declared update equations, checking moment residuals, update-sign disagreement, and lost updates.
Once all four optimizer and update checks have complete, valid evidence, any threshold violation establishes misalignment for this module.

AlignDiag returns a single alignment verdict with supporting states, checks, and observations, and passes confirmed violations with their dependency context to source diagnosis to investigate discrepancy origins and propagation.
The assessment identifies where discrepancies are observed; the following procedure tests their local origin and the effect of replacing the implicated computations.

\subsection{Alignment Assessment and Source Diagnosis}
\label{sec:assessment-diagnosis}

AlignDiag localizes multiple error sources at registered training boundaries and uses controlled interventions to validate their effects.
Each execution group fixes the model, checkpoint, inputs, initial states, and topology; sites are matched by step, layer, and role.
The process first separates local discrepancies from propagated differences, then tests whether neutralizing the resulting source set restores the required training endpoints.

\noindent\textbf{Same-input source checks.}
An observed difference between two executions can reflect different inputs arriving at an otherwise consistent operator.
At site \(j\), AlignDiag therefore evaluates the active computation and its trusted counterpart on the same current input \(h_j\), producing \(y_j=f_j(h_j)\) and \(\widetilde y_j=\widetilde f_j(h_j)\).
Their local distance is \(\|y_j-\widetilde y_j\|_2/\max(\|\widetilde y_j\|_2,\varepsilon)\), where \(\varepsilon>0\) stabilizes the denominator.
A discrepancy above the control-calibrated tolerance identifies a local candidate in that input context.
By holding the input fixed, the comparison attributes the measured difference to the local computation, while subsequent rescanning tests the operator under inputs changed by upstream neutralization.

\noindent\textbf{Cumulative neutralization and rescanning.}
Iterative localization alternates cumulative neutralization with rescanning, starting from an empty candidate set \(\mathcal S_0\).
Each round restarts from the same initial state and replaces computations in \(\mathcal S_k\) with trusted counterparts on their current inputs.
The replacements use the corresponding trusted derivative paths so that later gradients and updates reflect the intervened computation.
At the remaining registered sites, it compares active and trusted outputs on identical inputs and updates the candidate set by
\begin{equation}
\mathcal S_{k+1}
=
\mathcal S_k
\cup
\left\{
 j\in\mathcal J\setminus\mathcal S_k
 \;\middle|\;
 v_j^{(k)}=1,\;
 \delta_j^{(k)}>\tau_j
\right\},
\label{eq:localization-candidate-update}
\end{equation}
where \(\mathcal J\) contains the registered sites, \(v_j^{(k)}=1\) requires valid measurements from all expected ranks, and \(\delta_j^{(k)}\) is the maximum local discrepancy over the registered ranks and checked steps, compared with the frozen tolerance \(\tau_j\).
All newly detected sites enter the next mask together.
The next round neutralizes the expanded set and rescans the remaining sites.

Cumulative replacement and rescanning serve complementary purposes.
When several sources are already visible, adding them together avoids spending a separate round on each one.
When an upstream error masks a downstream source, neutralizing the upstream computation changes the downstream input and can reveal a discrepancy that was previously absent.
A complete scan with no new candidates ends the search; missing evidence or budget exhaustion leaves a partial result.
Responses are reused for the same mask and execution context, with additional runs limited by the query plan.

\noindent\textbf{Joint recovery and individual contributions.}
Building on these candidates, AlignDiag uses intervention-based validation to examine their effects.
Let \(P\) be the frozen candidate set.
Joint intervention replaces exactly \(P\) and compares the required outputs, loss, and parameter updates with a matched reference.
Requiring these endpoint classes together checks both the visible prediction and the resulting training update.
For each endpoint, rank, and checked step, the norm error is the relative \(L_2\) difference when the reference norm is nonzero and the absolute \(L_2\) difference otherwise.
Closure requires every registered endpoint check to pass its control-calibrated, frozen tolerance; our intervention evaluation checks both this norm error and maximum absolute difference.

Single-site intervention replaces only \(p\in P\), revealing which endpoints improve when that site is neutralized alone.
Withdrawal instead replaces \(P\setminus\{p\}\): it restores site \(p\) to its active implementation while keeping the other predicted sources neutralized.
If joint intervention restores the endpoints and withdrawing \(p\) reintroduces a mismatch, the comparison establishes that site's contribution in the jointly repaired context.
All subsets restart independently from the same initial state and use the same fixed endpoint criteria.
Gaps in the contribution evidence trigger further subset analysis within the query budget and available responses.

\noindent\textbf{Fresh paired confirmation.}
Finally, the candidate set is fixed for fresh paired runs.
The confirmation protocol schedules three new execution pairs, and recovery is reported as repeat-stable only after every pair passes the same endpoint checks.

Ultimately, the resulting report links source candidates and their discovery contexts to intervention effects, endpoint recovery, and unresolved checks, providing developers local evidence and replay results for investigating each candidate and tracing targeted changes.

\section{Evaluation}
\label{sec:evaluation}

We evaluate AlignDiag's ability to detect training-state errors, localize multiple sources, and validate their effects through intervention.
The evaluation connects three questions: whether calibrated assessment distinguishes faults from permitted variation; whether same-input search recovers source sets, including initially masked sources; and whether interventions at the predicted sites restore the required training endpoints.
We first report diagnostic effectiveness, then compare numerical criteria and search strategies, examine selected component contributions, and evaluate calibration on an additional target platform.

\setcounter{topnumber}{3}
\setcounter{bottomnumber}{2}
\setcounter{totalnumber}{5}
\renewcommand{\bottomfraction}{0.8}
\renewcommand{\floatpagefraction}{0.85}
\input{sections/evaluation-effectiveness}
\input{sections/evaluation-comparison}
\input{sections/evaluation-ablation}
\input{sections/evaluation-generalization}

\FloatBarrier

\section{Related Work}
\label{sec:related-work}

\noindent\textbf{Correctness checking and numerical criteria.} Differential testing and formal verification check implementation behavior and execution equivalence~\citep{liu2023nnsmith,wang2025d3,lu2025trainverify,arora2025tensorright}.
Floating-point analysis explains implementation-dependent variation~\citep{goldberg1991floatingpoint,micikevicius2018mixed}, while TrainCheck infers training invariants for runtime checks~\citep{jiang2025traincheck}.
AlignDiag calibrates state-specific rules to distinguish permitted variation from training errors.

\noindent\textbf{Cross-stack diagnosis.} Cross-stack diagnosis compares corresponding internal states: TTrace estimates numerical tolerances through reference perturbations~\citep{jiang2025ttrace}, OpGuard controls benign variation for bitwise training diagnosis~\citep{zhou2026opguard}, and Ekka diagnoses silent errors in LLM inference~\citep{gu2026ekka}.
AlignDiag connects state correspondence to multi-source training diagnosis.

\noindent\textbf{Intervention-based source localization.} Intervention-based debugging uses controlled changes to investigate error sources~\citep{zeller2002delta,cleve2005causes}.
TTrace's input rewriting gives corresponding modules identical inputs, separating local discrepancies from upstream propagation~\citep{jiang2025ttrace}.
While TTrace identifies multiple sources through same-input comparisons, it applies a uniform relative-error criterion across all computation sites.
AlignDiag extends multi-source diagnosis with stage-specific calibrated rules for forward outputs, backward gradients, and optimizer states, adds cumulative neutralization and residual rescanning to expose input-dependent masking.
Replacing detected sites with trusted computations can change downstream inputs, revealing previously masked sources during rescanning.
Joint interventions test recovery of logits, loss, and parameter updates; withdrawals assess contributions within the jointly repaired set, and fresh paired runs confirm recovery.

\section{Discussion}
\label{sec:discussion}

\subsection{Implications for Cross-Hardware Debugging}
\label{sec:discussion-implications}

The results show that local discrepancy, source-set recovery, and endpoint recovery provide complementary information for debugging.
Same-input comparisons identify local departures from trusted computation; cumulative neutralization and rescanning examine sources under the changed inputs produced by earlier interventions.
Joint repair and withdrawals then connect the predicted sites to their effects on logits, loss, and parameter updates.
The different responses to partial repair show why an improvement in one endpoint is insufficient to establish recovery of a training update.
Together, these observations motivate evaluating a diagnosis by both the sources it identifies and the training behavior restored by interventions at those sources.

The diagnostic report brings these complementary forms of evidence together, connecting an alignment violation to local evidence and a tested set of intervention targets for developers investigating a migration.
Single-site responses help explain which endpoints change, while withdrawals identify contributions in the jointly repaired context.
The resulting evidence can guide targeted implementation changes and subsequent regression checks.
Adapting this workflow to another target includes validating its state mappings and calibrating the applicable rules, as illustrated by the RTX 4090 assessment.

\subsection{Scope and Limitations}
\label{sec:discussion-scope}

Applying this diagnostic workflow relies on trusted computations, labeled calibration evidence, and valid mappings between registered states.
Its conclusions are therefore relative to those references and observation boundaries: a defect shared by both implementations may escape differential checks, and faults outside the registered sites may require additional instrumentation.
Joint recovery and withdrawals establish contributions under the tested inputs and replacement semantics; they do not establish a unique root-cause decomposition across all possible interventions.
Changes in numerical formats, state semantics, or backends call for revalidating the corresponding mappings and rules.

The empirical scope also differs between alignment assessment and multi-source diagnosis.
Stage-aware detection is evaluated on historical evidence across several architecture families, whereas the detailed multi-source localization and intervention experiments use controlled faults at four Qwen3-0.6B boundaries over two training steps.
These experiments establish source recovery and intervention effects in the evaluated setting; longer-term training quality and broader failure mechanisms require further evaluation.
The reported scan reduction measures localization work.
End-to-end cost also includes instrumentation, trusted computation, and physical replay, whose combined overhead is not characterized by scan counts.

Building on this evaluation, the next steps are to extend intervention assessment to gradient synchronization and optimizer-state transitions, examine longer and more varied training workloads, and measure complete diagnosis costs.
These extensions would broaden the tested coverage while preserving the connection between local evidence, source contributions, and endpoint recovery.

\section{Conclusion}
\label{sec:conclusion}

We present AlignDiag, a framework that combines stage-aware alignment assessment with multi-source fault diagnosis for cross-hardware training.
Calibrated rules distinguish permitted numerical variation from training errors, and same-input comparisons with cumulative neutralization and rescanning recover source sets in the evaluated controlled cases.
Joint interventions, withdrawals, and fresh paired executions connect these sources to recovery of logits, loss, and parameter updates.
The evaluation demonstrates the value of assessing multiple sources together and checking their effects across training endpoints.
By linking alignment decisions to local evidence and intervention outcomes, AlignDiag gives developers a concrete basis for investigating and validating changes to migrated training implementations.

\subsection*{AI use statement}

In this work, we used generative AI tools for assistance with mathematical
proofs, debugging method implementations, writing and running programs to
generate data according to author-specified rules, cleaning and reformatting
datasets, translation, and interpretation of experimental results.
We have not used generative AI tools for proposing or refining research
hypotheses, developing the conceptual framework, designing the core methodology
or experiments, or qualitative and thematic data analysis, and formulating new
mathematical claims is not applicable to this work.
Additionally, we used generative AI tools for manuscript drafting and language
editing, literature organization, submission of experiment scripts, and LaTeX
formatting. The figures and plots were created by the authors; no AI-generated
images were used.
We have reviewed all AI-assisted work. This review covered the AI-assisted
proofs, code and data-processing workflows, interpretations of results, and
manuscript text.
We take responsibility for the final content of this work, including text,
claims or artifacts produced with the aid of generative AI.

\bibliography{iclr2027_conference}
\bibliographystyle{iclr2027_conference}

\end{document}

%% file: math_commands.tex
\usepackage{amsmath,amsfonts,bm}

\def\eqref#1{equation~\ref{#1}}

\def\1{\bm{1}}

\DeclareMathAlphabet{\mathsfit}{\encodingdefault}{\sfdefault}{m}{sl}
\SetMathAlphabet{\mathsfit}{bold}{\encodingdefault}{\sfdefault}{bx}{n}

%% file: tables/intro_system_comparison.tex
\begin{table}[t]
\caption{Comparison of existing systems and AlignDiag across target settings, comparison metrics, and diagnostic capabilities. $\theta^\star$ denotes calibrated thresholds. Role-aware metrics apply stage-specific decision rules to forward outputs, backward gradients, and optimizer states.}
\label{tab:intro-system-comparison}
\centering
\setlength{\tabcolsep}{2.8pt}
\renewcommand{\arraystretch}{1.12}
\resizebox{\linewidth}{!}{%
\begin{tabular}{@{}
    >{\raggedright\arraybackslash}m{116.5pt}
    >{\centering\arraybackslash}m{76.2pt}
    >{\centering\arraybackslash}m{88.4pt}
    >{\centering\arraybackslash}m{53pt}
    >{\centering\arraybackslash}m{56.2pt}
    >{\centering\arraybackslash}m{50.7pt}
    >{\centering\arraybackslash}m{56.7pt}@{}}
\toprule
\textbf{System} &
\textbf{Target} &
\textbf{Metric} &
\textbf{Cross\newline hardware} &
\textbf{Localization} &
\textbf{Numerical\newline tolerances} &
\textbf{Downstream\newline recovery} \\
\midrule
Ekka~\citep{gu2026ekka} & Cross-graph & Normalized L2 & $\times$ & First module & $\checkmark$ & $\times$ \\
\addlinespace[3pt]
OpGuard~\citep{zhou2026opguard} & Cross-parallelism & Bitwise & $\checkmark$ & First operator & $\times$ & $\times$ \\
\addlinespace[3pt]
TTrace~\citep{jiang2025ttrace} & Cross-parallelism & Rel. Frobenius error & $\times$ & Multi source & $\checkmark$ & $\times$ \\
\addlinespace[3pt]
msProbe~\citep{ascend2026msprobe} & Cross-framework & Cos, abs/relative error & Partial & First module & $\checkmark$ & $\times$ \\
\addlinespace[3pt]
DriftBench~\citep{vitale2026driftbench} & Cross-migration & Output flip rate & $\checkmark$ & $\times$ & $\times$ & $\times$ \\
\midrule
\rowcolor[RGB]{232,241,250}
\textbf{AlignDiag (Ours)} & \textbf{Cross-migration} & \textbf{Role-aware + $\theta^\star$} & $\boldsymbol{\checkmark}$ & \textbf{Multi source} & $\boldsymbol{\checkmark}$ & $\boldsymbol{\checkmark}$ \\
\bottomrule
\end{tabular}%
}
\end{table}

%% file: sections/evaluation-effectiveness.tex
\subsection{Implementation and Experimental Setup}
\label{sec:implementation-setup}

AlignDiag is implemented in Python on PyTorch with backend-specific adapters, using hooks at module boundaries and optimizer steps.
The evidence library contains 5,861 pairs across 844 groups from CPUs, NVIDIA H100/H200 GPUs, and Ascend 910B2C NPUs, spanning Dense, MoE, and Sparse architectures (Qwen3, Llama, OLMo, Mixtral, GLM, Kimi) across 17 mechanism categories with lineage-isolated data splitting.
Matched controls and controlled faults provide labels with frozen configurations.

\noindent\textbf{Detection cohorts and scoring.}
Forward assessment uses 858 pairs from 53 groups: out-of-fold predictions for 44 development groups and fixed-rule predictions for nine validation groups.
Backward assessment uses 1,114 pairs from 24 test groups after calibration on 72 training groups; its parameter-update subset contains 318 pairs from 22 groups.
Accuracy is pair-weighted.
Class recall is averaged equally over groups containing that class, and balanced accuracy averages the two class recalls.
The evidence-library total describes the available collection; each reported result uses its stated evaluation cohort.

\noindent\textbf{Controlled localization.}
Prospective evaluation uses Qwen3-0.6B on H200 and Ascend 910B2C with four ranks (DP=2, CP=2), global batch size 16, sequence length 512, seed 42, and two fixed token batches over two training steps.
Four registered sites expose attention RMSNorm in layers 0 and 27 and RoPE/Softmax in layer 14, using zero-based indices.
Controlled precision changes violate the FP32 computation requirement declared for these sites.
Eight calibration and eight validation groups are separate from the 32 paired test inputs.
The same-input relative-\(L_2\) threshold is fixed at zero after clean calibration in this setting.
The search uses observed local discrepancies; injected sites and source counts are used only for scoring after predictions are frozen.

\noindent\textbf{Frozen rules.}
Detection thresholds, local search tolerances, and endpoint recovery tolerances serve different comparisons and are calibrated separately.
The deployed Dense forward supplementary check uses count threshold \(260096\) and allclose tolerances \(a=r=10^{-4}\); the backward boundary is \(0\), the optimizer-state residual threshold is \(2.1134752614671015\times10^{-7}\), and sign/lost-update thresholds are \(0\).
Historical forward predictions retain their fold-specific rules; historical backward assessment retains its registered exact-match-proportion fallback when direct evidence is unavailable.
Recovery tolerances and the intervention cohort are specified with their results below.

\subsection{Diagnostic Effectiveness}
\label{sec:diagnostic-effectiveness}

\noindent\textbf{Detection across training stages.}
AlignDiag achieves 91.10\% forward and 90.17\% backward group-balanced accuracy in Table~\ref{tab:detection-performance}.
Overall correctness reaches 98.61\% accuracy and 91.90\% balanced accuracy.
Forward and backward assessment provide complementary coverage of outputs, gradients, and parameter updates.
The parameter-update row uses the complete stage-chain assessment, connecting update observations with upstream evidence.
Fault recall varies across architecture families: the Dense subsets achieve 78.95\% forward and 73.85\% backward fault recall.
Section~\ref{sec:prior-comparison} examines the sensitivity--false-alarm tradeoff underlying these results.

\begin{table}[!htbp]
\centering
\setlength{\belowcaptionskip}{4pt}
\caption{\textbf{AlignDiag detection performance across training stages.}
Accuracy is pair-weighted; recalls and balanced accuracy are group-weighted.
Parameter update is a subset of Backward and uses the complete stage-chain verdict; Overall is the combined full-model verdict.}
\label{tab:detection-performance}
\small
\setlength{\tabcolsep}{5pt}
\renewcommand{\arraystretch}{1.06}
\begin{tabular*}{\linewidth}{@{\extracolsep{\fill}}lrrrr@{}}
\toprule
\multirow{2}{*}{Training stage} & \multirow{2}{*}{Accuracy (\%)} & \multicolumn{2}{c}{Recall (\%)} & \multirow{2}{*}{\shortstack{Balanced\\accuracy (\%)}} \\
\cmidrule(lr){3-4}
& & Aligned & Misaligned & \\
\midrule
Forward & 99.07 & 95.24 & 86.96 & 91.10 \\
Backward & 94.17 & 100.00 & 80.35 & 90.17 \\
\quad Parameter update & 100.00 & 100.00 & 100.00 & 100.00 \\
\midrule
Overall & 98.61 & 95.24 & 88.56 & 91.90 \\
\bottomrule
\end{tabular*}
\end{table}

\noindent\textbf{Recovery of source sets.}
On controlled faults at four boundaries in Qwen3-0.6B, AlignDiag exactly recovers all 16 source subsets across 32 paired input groups on both H200 and NPU.
The inputs contain 8, 6, 10, 7, and 1 instances with zero through four sources, respectively.
On each platform, all 24 faulty inputs yield the exact injected set, covering 51 source occurrences without missing or extra sites; all eight clean inputs return an empty set.
Exact-set recovery compares the frozen prediction with injection ground truth, and the same inputs are paired across hardware.
These results test recovery of the complete set, beyond finding one discrepant operator.
All sources in this cohort are initially visible: one scan discovers the sources and a second confirms no new candidates; clean inputs terminate after one scan.
Section~\ref{sec:prior-comparison} tests the effect of rescanning when a source is initially masked.

\noindent\textbf{Intervention-based explanation and repair.}
We next test whether the predicted sites explain the observed training discrepancies through joint repair, single-site repair, and withdrawal.
Every repair subset starts independently from the same initial state and uses trusted computations and their derivative paths; H200 and NPU results are each compared with clean references on the same hardware.
Replacements are applied at step 0, with their consequences checked at steps 0 and 1.
Three clean calibration runs fix per-endpoint tolerances from the largest pairwise maximum-absolute and norm differences, followed by three additional clean references for paired confirmation.
The norm criterion follows Section~\ref{sec:assessment-diagnosis}, including absolute \(L_2\) error for a zero reference norm.
Recovery requires both measures to pass for complete logits, unrounded losses, and updates of all 311 trainable parameter tensors across every rank and both steps.

\begin{figure}[!htbp]
\centering
\includegraphics[width=\linewidth]{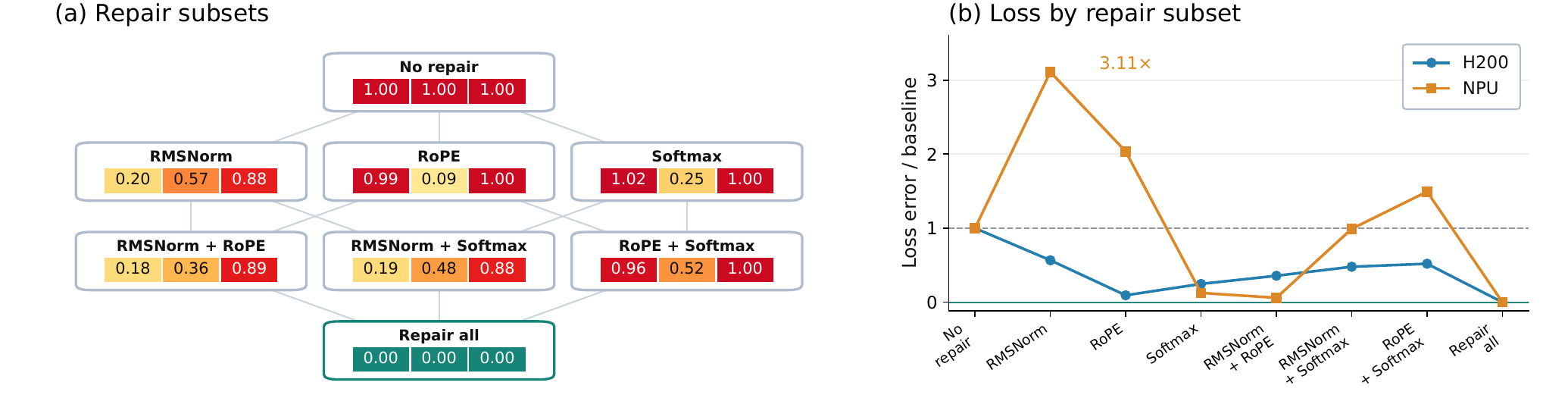}\par\nointerlineskip
\caption{\textbf{Joint and partial repair in a three-source case.}
(a) Independently executed repair subsets on H200; cells show logit, loss, and update errors, respectively.
(b) Loss responses on H200 and NPU.
RMSNorm is in layer 0; RoPE and Softmax are in layer 14.
Each error is the maximum absolute difference over ranks, steps, and endpoint coordinates, divided by the same-hardware no-repair error.
Edges add one repaired site; curves connect independent repair conditions.
Joint repair restores all three endpoint classes, whereas a partial repair can improve one endpoint and worsen another.}
\label{fig:repair-mechanisms}
\end{figure}

In the three-source case in Figure~\ref{fig:repair-mechanisms}, AlignDiag identifies RMSNorm layer 0, RoPE layer 14, and Softmax layer 14.
Their joint repair eliminates logit, loss, and parameter-update errors on both H200 and NPU, while every proper subset leaves residual mismatches.
The subset structure connects joint recovery to the role of each predicted site: withdrawing any one repair breaks complete recovery.
Partial repairs also reveal endpoint-dependent effects: on H200, repairing only RMSNorm reduces logit error to 19.5\% while leaving update error at 87.8\%; on NPU, it reduces logit error but increases loss error to 3.11$\times$ baseline.
An improvement in one endpoint therefore does not establish recovery of the training update; checking logits, loss, and updates together makes that distinction explicit.

\noindent\textbf{Contribution and intervention controls.}
The fixed intervention snapshot contains 56 completed hardware--case results out of 72 planned combinations: 23 on H200 and 33 on NPU, covering 36 distinct inputs.
Among the 37 results with nonempty candidate sets, joint repair restores all checked endpoints in each of three paired repetitions, for 111 successful runs; all 77 candidate-level withdrawals reintroduce mismatches.
Across the 21 multi-source results within this set, joint repair restores all checked endpoints, while single-site repairs and withdrawals leave residual mismatches.
The remaining 19 completed results have empty predicted sets and pass baseline endpoint checks.

Table~\ref{tab:intervention-controls} tests the role of the selected positions and the intervention machinery.
Where an equal-size, disjoint set of registered non-candidate sites is available, replacing those sites restores no case (0/22 eligible results).
Replacing eligible strictly downstream non-candidate sites that exhibit propagated differences also restores no case (0/19).
Both controls use three runs per eligible hardware--case result.
Writing back the active output and executing a no-op each preserve the original baseline in all 56 completed results.
Together with joint repair and withdrawals, these comparisons support the specific predicted sites as actionable intervention targets.

\begin{table}[!htbp]
\centering
\small
\setlength{\tabcolsep}{4pt}
\renewcommand{\arraystretch}{1.08}
\caption{\textbf{Intervention evidence and controls in the completed snapshot.}
Results are hardware--case counts, except for candidate-level withdrawals.
Alternative-site and downstream-site controls include only eligible cases; each is repeated three times.
The 21 multi-source results are a subset of the 37 nonempty predictions.
Counts summarize intervention outcomes, separately from the ground-truth source-set evaluation above.}
\label{tab:intervention-controls}
\begin{tabular}{@{}p{0.44\linewidth}p{0.49\linewidth}@{}}
\toprule
Intervention & Observed outcome \\
\midrule
Joint repair of the predicted set & 37/37 results recover in all three pairs \\
Withdrawal of one predicted repair & 77/77 candidate tests reintroduce mismatch \\
Equal-size non-candidate replacement & 0/22 eligible results recover \\
Downstream non-candidate replacement & 0/19 eligible results recover \\
Write back the active output & 56/56 results preserve the baseline \\
No-op & 56/56 results preserve the baseline \\
\bottomrule
\end{tabular}
\end{table}

%% file: sections/evaluation-comparison.tex
\subsection{Comparison of Numerical Criteria and Localization Strategies}
\label{sec:prior-comparison}

\begin{figure}[!htbp]
\centering
\includegraphics[width=\linewidth]{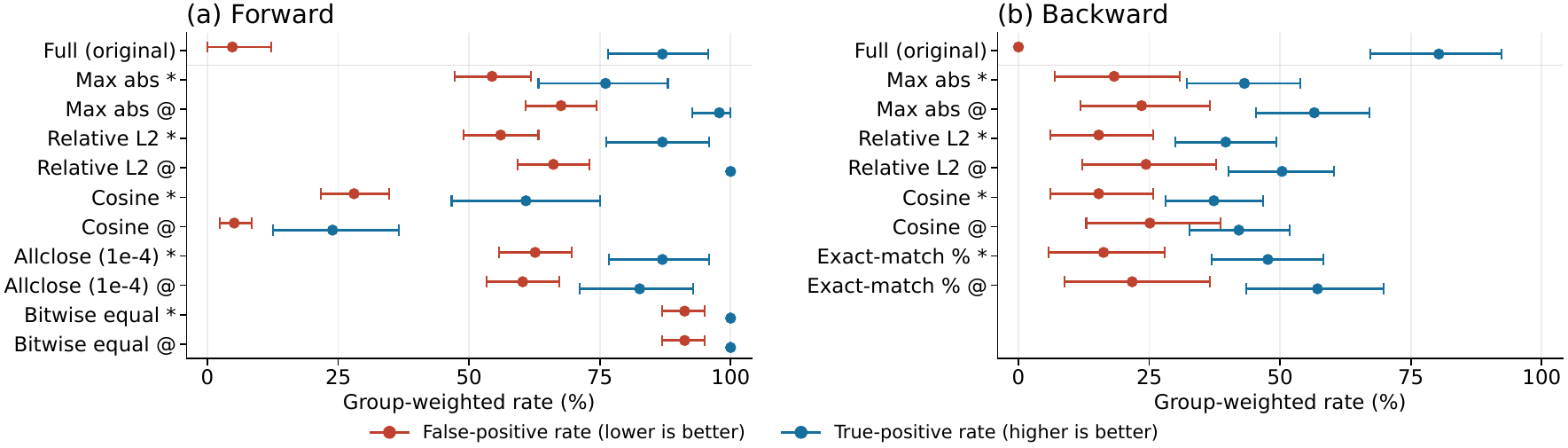}\par\nointerlineskip
\caption{\textbf{Numerical criteria and calibration granularity.}
(a) Forward; (b) backward.
Red/blue points show group-weighted false-positive/fault-recall rates with 95\% confidence intervals.
Thresholds are fitted on training data and frozen for evaluation.
An asterisk (*) denotes one shared threshold; @ denotes calibration by tensor role in forward assessment and computation stage in backward assessment.
Full (original) denotes AlignDiag's complete assessment.}
\label{fig:numerical-criteria-calibration}
\end{figure}

\noindent\textbf{Error detection.}
We compare AlignDiag with representative numerical criteria: PyTorch allclose, relative norm error~\citep{jiang2025ttrace}, maximum absolute error, and cosine similarity~\citep{ascend2026msprobe}, fitting their thresholds on training data (Figure~\ref{fig:numerical-criteria-calibration}).
The criteria use the same stage-specific evaluation groups as AlignDiag, with thresholds frozen for evaluation.
In forward assessment, AlignDiag achieves 86.96\% fault recall at 4.76\% false positives.
Shared-threshold relative-\(L_2\) and allclose baselines reach the same recall with 56.04\% and 62.64\% false positives, respectively; AlignDiag reduces false positives by 51--58 percentage points.
Cosine similarity reduces false positives to 28.02\% but recall falls to 60.87\%.
In backward assessment, AlignDiag achieves 80.35\% recall with zero false positives, while stage-specific baselines reach 42.12\%--57.15\% recall at 21.74\%--25.12\% false positives.
These comparisons show why fault sensitivity and tolerance for permitted variation must be considered together when constructing diagnostic rules.

\begin{figure}[!htbp]
\centering
\includegraphics[width=\linewidth,trim=0bp 0.52bp 0bp 0bp,clip]{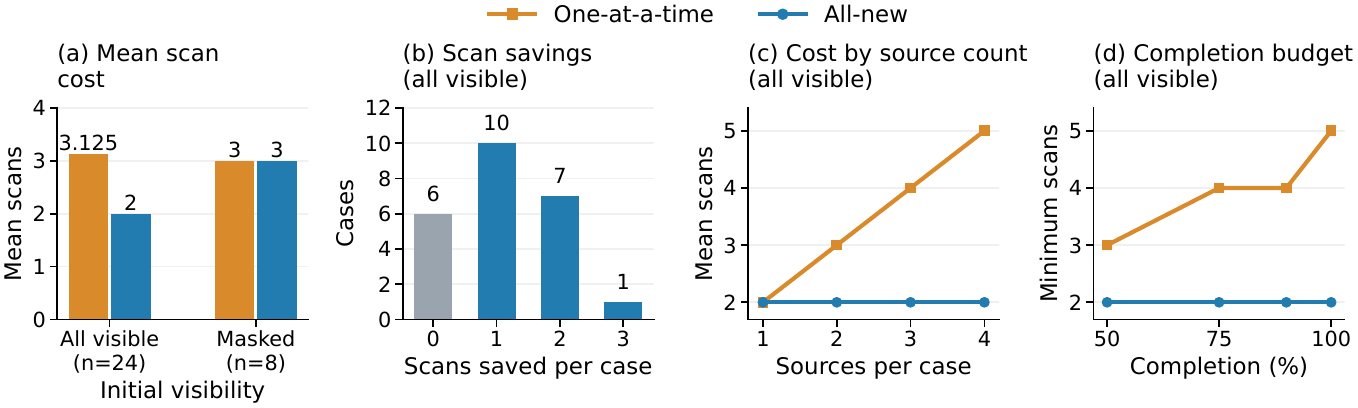}\par\nointerlineskip
\caption{\textbf{Localization completeness and scan cost on NPU.}
(a) Mean scans for 24 all-visible and eight partly masked faulty inputs; (b) per-case savings for all-visible inputs;
(c) scan cost by source count, with 6, 10, 7, and 1 inputs containing one through four sources;
(d) scan budgets for the completed fraction of all-visible inputs.
All-new denotes AlignDiag.
Completion requires exact source recovery and a no-new-source stopping scan.
All-new reduces all-visible scans from 75 to 48; both iterative strategies require three scans for masked inputs.}
\label{fig:localization-cost}
\end{figure}

\noindent\textbf{Source localization.}
We compare AlignDiag's multi-source search with First-only and One-at-a-time strategies on Qwen3-0.6B/NPU.
The strategies share inputs, initial states, registered sites, local criteria, and trusted replacements.
First-only reports the first detected site and stops after the initial scan.
One-at-a-time adds one newly detected site per round, whereas AlignDiag (All-new in Figure~\ref{fig:localization-cost}) adds all new sites.
Both iterative strategies use a five-scan budget and stop after a complete scan finds no new candidate.
A scan covers four sites, four ranks, and two steps; counts include the initial and final no-new-source scans.

The all-visible cohort reuses the 24 faulty and eight clean inputs from Section~\ref{sec:diagnostic-effectiveness}.
To test input-dependent masking, a second cohort contains eight two-source faulty inputs and four clean inputs using a controlled zero-QK construction, where an upstream fault initially hides a downstream source.
Both iterative strategies exactly recover every source set in both cohorts, while First-only succeeds in 6/24 all-visible and 0/8 masked faulty cases.
All three strategies return empty sets on the clean inputs.
Thus, reporting one discrepant operator leaves the multi-source task incomplete even when every source is initially visible.

When sources are initially visible, adding them together reduces total scans from 75 to 48, a 36.0\% reduction (95\% paired input-group bootstrap interval: 28.4--42.2\%, 10,000 resamples).
At a two-scan budget, AlignDiag completes all 24 all-visible cases, compared with six for One-at-a-time.
Across one to four initially visible sources, AlignDiag requires two scans, compared with two to five for One-at-a-time.
In the masked cohort, both iterative strategies require three scans: discover the upstream source, expose the downstream source after neutralization, and confirm no further candidate.
The two cohorts therefore demonstrate complementary roles of the search: adding visible sources together reduces scans, while rescanning changed inputs recovers sources that were initially hidden.
The cost comparison measures localization scans; fresh recovery confirmation is evaluated separately.

%% file: sections/evaluation-ablation.tex
\subsection{Component Contributions and Calibration}
\label{sec:component-calibration}

\noindent\textbf{Current-stage and upstream evidence.}
We examine the backward stage chain on the same 24-group, 1,114-pair cohort under its frozen rules.
Removing current-stage evidence reduces balanced accuracy from 90.17\% to 83.37\%; removing upstream evidence reduces it to 88.35\%.
The ablations add 163 and 17 missed faulty pairs, respectively.
Current-stage checks identify discrepancies at the observed computation, while upstream evidence preserves information about errors propagated into that computation.
Their complementary contributions support the joint stage-chain assessment in Section~\ref{sec:rule-construction}.

\noindent\textbf{Metric combination and calibration granularity.}
Figure~\ref{fig:numerical-criteria-calibration} also tests whether individual numerical criteria can replace combined decisions.
In backward assessment, the strongest single criterion, stage-specific exact-match proportion, achieves 67.71\% balanced accuracy versus AlignDiag's 90.17\%.
The effects of finer-grained thresholds vary across metrics, highlighting the need to balance fault sensitivity and numerical tolerance during calibration.
The comparison supports evaluating metric choice and rule composition together with the state-specific thresholds.

%% file: sections/evaluation-generalization.tex
\subsection{Adaptation to an Additional Target Platform}
\label{sec:generalization-cases}

To examine how the calibration workflow applies to an additional target platform, we evaluate NVIDIA RTX 4090 using H200 as reference.
Metric combinations and numerical parameters are adapted using 44 repository groups and 30 RTX-specific groups for calibration, with 50 target-hardware groups held out for validation.
Forward and backward balanced accuracy reach 97.78\% and 92.89\%, with fault recalls of 100\% and 93.33\%, respectively.
This experiment illustrates how reusable evidence and target-specific calibration extend alignment assessment to another hardware configuration.